\documentclass[a4paper,UKenglish,cleveref, autoref, thm-restate]{tgdk-v2021}

\pdfoutput=1 
\hideTGDK  

\usepackage{tikz}
\usetikzlibrary{arrows.meta,positioning,shadows.blur,backgrounds,calc}

\usepackage{booktabs}

\title{From OWL to Wikibase: Remodelling, Migration and Rule-Based Validation of a Knowledge Graph for Mathematical Models}

\titlerunning{From OWL to Wikibase: Knowledge Graph for Mathematical Models}

\author{Aurela Shehu\footnote{corresponding author}}{Weierstrass Institute for Applied Analysis and Stochastics, Germany \and \url{https://www.wias-berlin.de/contact/staff/index.jsp?lang=0&uname=shehu} }{aurela.shehu@wias-berlin.de}{https://orcid.org/0000-0002-1994-0612}{
}

\author{Eloi Ferrer}{Zuse Institute Berlin, Germany \and \url{https://www.zib.de/index.php/de/members/ferrer} }{ferrer@zib.de}{https://orcid.org/0009-0009-2327-2619}{}

\author{Thomas Koprucki}{Weierstrass Institute for Applied Analysis and Stochastics, Germany \and \url{https://www.wias-berlin.de/~koprucki/} }{thomas.koprucki@wias-berlin.de}{https://orcid.org/0000-0001-6235-9412}{}

\author{Daniel Mietchen}{FIZ Karlsruhe – Leibniz Institute for Information Infrastructure, Germany \and Leibniz Institute of Freshwater Ecology and Inland Fisheries, Germany \and Free University of Berlin, Germany \and Institute for Globally Distributed Open Research and Education (IGDORE), Jena, Germany \and \url{https://github.com/Daniel-Mietchen} }{daniel.mietchen@fiz-karlsruhe.de}{https://orcid.org/0000-0001-9488-1870}{}

\author{Bj\"{o}rn Schembera}{Institute of Applied Analysis and Numerical Simulation, University of Stuttgart, Germany \and \url{https://www.ians.uni-stuttgart.de/institute/team/Schembera-00001/} }{bjoern.schembera@mathematik.uni-stuttgart.de}{https://orcid.org/0000-0003-2860-6621}{}

\author{Burkhard Schmidt}{Weierstrass Institute for Applied Analysis and Stochastics, Germany \and \url{https://www.wias-berlin.de/~schmidt/} }{burkhard.schmidt@wias-berlin.de}{https://orcid.org/0000-0002-9658-499X}{}

\author{Karsten Tabelow}{Weierstrass Institute for Applied Analysis and Stochastics, Germany \and \url{https://www.wias-berlin.de/people/tabelow/} }{karsten.tabelow@wias-berlin.de}{https://orcid.org/0000-0003-1274-9951}{}

\authorrunning{A. Shehu et al.}

\Copyright{Aurela Shehu and Eloi Ferrer and Thomas Koprucki and Daniel Mietchen and Bj\"{o}rn Schembera and Burkhard Schmidt and Karsten Tabelow}



\category{}

\relatedversion{}

\supplement{Supplementary information: Zenodo record \href{https://doi.org/10.5281/zenodo.21339424} {doi:10.5281/zenodo.21339424}\newline
MathModDB version at the MaRDI portal: \href{https://portal.mardi4nfdi.de/wiki/MathModDB}{https://portal.mardi4nfdi.de/wiki/MathModDB}\newline
MathModDB OWL version at GitHub: \href{https://github.com/MaRDI4NFDI/MathModDB}{https://github.com/MaRDI4NFDI/MathModDB}\newline
MathModDB OWL version at Zenodo: \href{https://zenodo.org/records/22010129}{https://zenodo.org/records/22010129}\newline
Widoco documentation of MathModDB OWL version: \href{https://mardi4nfdi.github.io/MathModDB/}{https://mardi4nfdi.github.io/MathModDB/}\newline
Conversion script from OWL to Wikibase: \href{https://github.com/MaRDI4NFDI/MathModDB-Importer}{https://github.com/MaRDI4NFDI/MathModDB-Importer}
}

\funding{A.~Shehu, E.~Ferrer, T.~Koprucki, B.~Schembera, B.~Schmidt, K.~Tabelow were funded by the Deutsche Forschungsgemeinschaft (DFG, German Research Foundation) under the National Research Data Infrastructure - NFDI 29/2 - project number 460135501.}

\acknowledgements{Generative AI tools, including Claude (Anthropic), were used to improve the wording of the manuscript and to check it for consistency, to create or revise Figures~\ref{fig:MathModDBOntology}, \ref{fig:mapping} and~\ref{fig:importWorkflow}, and to assist in implementing the rule mining and validation scripts provided in the supplementary material. The research design, the remodelling and mapping decisions, the rules and all decisions on mined proposals were made by the authors. The scripts were reviewed and tested by the authors, and every violation they reported was inspected manually (Sec.~\ref{sec:Violations}). The authors take full responsibility for the content.}

\nolinenumbers 

\hideDateSubmission
\hideDateAcceptance
\makeatletter
\def\DatePublishedHeading{}
\makeatother
\DatePublished{\relax}
\SectionAreaEditor{}

\begin{document}

\maketitle

\begin{abstract}
Migrating a formally modelled OWL ontology into Wikidata or another Wikibase instance is often treated as a structural mapping problem: finding Wikibase items and properties~-- ideally aligned with Wikidata~-- that correspond to OWL classes and properties. This view, however, overlooks harder challenges that determine whether the migration succeeds: deciding when a relation should become a qualifier rather than a separate statement, remodelling boolean properties as instances of specialized items, and preserving the ontology's semantic rigor once it is no longer enforced by OWL but instead maintained within an open, community-editable knowledge graph. This paper presents a case study of such a migration for the example of MathModDB, a research knowledge graph of mathematical models, into the MaRDI portal, a Wikibase instance for mathematical research data. We describe a general three-pass import strategy that reuses existing Wikidata items and properties wherever possible: first, creating one Wikibase item per OWL individual; second, attaching statements, reconstructing role-bearing relations via qualifiers; and third, normalizing inverse relations. Since Wikibase imposes no ontological constraints by default, and its standard property constraints apply to all uses of a property rather than to a class within a subgraph, we first expressed the constraints of the original ontology as ShEx-based EntitySchemas, then translated them into SPARQL-based validation rules, and extended these with rules mined from the knowledge graph itself, each of which becomes effective only after approval by a domain expert. Applied to MathModDB, this raised the share of statements checked by at least one rule from 54\,\% to 84\,\%, and all reported violations were confirmed as errors in the data. While grounded in a specific case study, the import strategy and validation framework we present are general and can be applied to any domain-specific ontology and knowledge graph to be integrated into Wikidata or another Wikibase-powered knowledge graph, with the goal of enabling continued, quality-controlled, community-driven contribution.
\end{abstract}

\section{Introduction and related work}
\label{sec:intro-relatedWork}

Wikibase, the open-source software underlying the public knowledge base Wikidata~\cite{Vrandevcic2014}, has become a widely adopted platform for knowledge graph development based on the paradigm of Linked Open Data~(LOD)~\cite{Diefenbach2021wikibase,wikibase}. Key advantages include full version history, item-level discussion pages for collaborative quality assurance and a low barrier to entry that encourages broad community participation. The underlying data model supports qualified and referenced statements, allowing claims to be enriched semantically and their provenance to be traced, alongside built-in multilingual labels, descriptions and aliases for items and properties. 
Beyond Wikidata, numerous domain-specific Wikibase instances illustrate the platform's flexibility for specialized knowledge graphs. For instance, Enslaved\footnote{https://enslaved.org/} is a Wikibase knowledge graph documenting the peoples and individuals of the historical slave trade, while the Rhizome Artbase\footnote{https://artbase.rhizome.org/wiki/Main\_Page} catalogues born-digital artworks spanning from 1983 to the present day. Kunstenpunt\footnote{https://www.kunsten.be/en/}, the Flanders Arts Institute, hosts a Wikibase instance of more than one million pages to collect metadata on the artistic activities of Flemish artists, illustrating the scale such deployments can reach outside academic or research contexts. Other instances address more technical domains: Lingua Libre\footnote{https://lingualibre.org/app/} models audiovisual and linguistic data, and OSM Wikibase\footnote{https://wiki.openstreetmap.org/wiki/Data\_items} documents the map-data schema and tagging conventions used within OpenStreetMap. The diversity of such deployments is further reflected in the Wikibase Registry\footnote{https://wikibase.world/wiki/Project:Home} itself, a meta-registry that catalogues known Wikibase instances across domains. As of December 2026, there are more than 2,500 Wikibase instances online\footnote{https://tinyurl.com/59rvujp5}. These examples and others~\cite{Burgstaller2016wikidata,Rossenova2022wikidata,Waagmeester2020wikidata} show that Wikibase as a technological basis and Wikidata as a general scientific database~\cite{Mora2019systematic,Farda2019wikidata,Mietchen2015enabling} have become cornerstones for publishing scientific data on the Semantic Web, as envisioned by Tim Berners-Lee~\cite{BernersLee2001}, thereby fostering the paradigm of Open Science.

However, the mentioned advantages are not without trade-offs. Unlike systems based on OWL, the Web Ontology Language~\cite{W3C-OWL2}, Wikibase does not impose ontological constraints by default; by design, any contributor may add or modify items, properties and statements without restrictions on which statements are used to connect which classes of items. Nevertheless, the platform does provide tooling for expressing constraints (e.g. regarding the mapping from subjects to objects), including the WikibaseQualityConstraints extension~\cite{WikibaseQualityConstraints}, whose property constraints have been formalized in SHACL and SPARQL~\cite{Ferranti2024}, and EntitySchemas based on Shape Expressions (ShEx)~\cite{prud2014shape}, which have been used to guide data curation and validation in Wikidata~\cite{Thornton2019shex}. Note that these are not applied by default but must be explicitly defined, adapted to the needs of the specific knowledge graph, and actively maintained as the data model evolves. The alternative tradition of formal ontology engineering, using OWL, tools such as Protégé~\cite{Musen2015}, and triple stores such as Apache Jena~\cite{ApacheJena}, rests on structural guarantees and formal-logic constraints that open platforms such as Wikibase do not provide by design: enforced domain and range constraints reduce the likelihood of semantic errors, while automated reasoning allows implicit knowledge to be derived automatically. 

The migration of knowledge graphs between OWL-based and Wikibase systems is of key importance for bridging the formal rigor of ontology engineering with the collaborative, community-driven infrastructure that platforms like Wikibase provide. In the present paper, we focus on the migration from OWL to Wikibase; the reverse conversion, which keeps an OWL version in sync with the Wikibase version, is outlined in Sec.~\ref{sec:Conversion}. We illustrate that process for the example of MathModDB, a knowledge graph for mathematical models across disciplines from the natural sciences to engineering and the social sciences. MathModDB is being developed within the Mathematical Research Data Initiative (MaRDI), which is part of the German National Research Data Infrastructure (NFDI). Several other NFDI consortia also use Wikibase as the backbone for their knowledge graphs, including FactGrid (NFDI4Memory)\footnote{https://database.factgrid.de/wiki/Main\_Page}, BERD@NFDI and NFDI4Culture, where transparency, traceability, and open access to research data are central principles. From its original OWL-based representation~\cite{Schembera2024}, the MathModDB database has been migrated with the goal to embed it as a subgraph into the MaRDI knowledge graph~\cite{schubotz2023bravo}. Hosted within the MaRDI portal, a Wikibase instance that additionally integrates among others the databases from zbMATH (mathematical literature) and swMATH (mathematical software), the MaRDI knowledge graph reuses, wherever possible, existing Wikidata items and properties to ensure full Wikidata compliance.

In the literature, there exists a growing body of work on OWL to Wikibase transfer. O2WB~\cite{dobriy2023o2wb} is a command line tool that enables the reuse of ontologies in Wikibase, while a preceding paper~\cite{dobriy2022analysing} compares the Wikibase data model to the RDF data model and lists a series of challenges for importing existing ontologies into Wikibase. Both works treat the migration problem as primarily structural, focusing on how OWL constructs can be mapped to Wikibase entities and properties -- a perspective further supported by~\cite{haller2022analysis}, which characterizes the structural gap between RDFS/OWL semantics and the Wikidata data model and shows that several OWL constructs have no direct Wikidata equivalent. Since Wikidata is built on Wikibase, the gap in the data model applies to any Wikibase instance such as the MaRDI portal. How wide the gap is in practice, however, depends on the instance: a fresh Wikibase starts without the domain-specific properties, classes and constraints a migrated ontology needs, and may have local semantic needs that Wikidata does not serve, whereas a mature instance can build such infrastructure according to local needs and thereby narrow the gap below that of Wikidata. The MaRDI portal illustrates the latter: for MathModDB, properties without a Wikidata counterpart were created locally (Sec.~\ref{sec:Remodeling}), and the validation rules presented in Sec.~\ref{sec:Validation} provide constraint infrastructure tailored to the domain. Complementarily,~\cite{shimizu2024ontology} proposes ontology design patterns for building ontologies that can easily be integrated into a Wikibase instance. However, closing this structural gap in practice often requires manual remodelling decisions beyond what automated or pattern-based mappings can offer. Similarly to~\cite{lindemann2023ontolex}, which maps an existing ontology -- in this case OntoLex-Lemon -- onto Wikibase, we map the MathModDB ontology onto Wikibase through manual property mapping and data transformation, to capture fine-grained structural differences and to ensure semantic quality and reusability. A comparable instance-level import is presented by~\cite{wittenborg2026aerospace}, which migrates a domain ontology for aerospace engineering into Wikibase using a staged pipeline -- first importing classes to establish the subclass hierarchy, then individuals enriched with provenance data -- though, unlike our approach, it does not address the loss of OWL's formal constraints or propose a corresponding validation strategy.

Following migration, a key challenge is preserving the ontological rigor previously enforced by the OWL representation. Previous work on schema-related tasks has approached this from several perspectives. One line of work automatically determines which Wikidata items a predefined EntitySchema should be applied to~\cite{Turki2023}; in our setting, item--schema associations are explicitly defined by the data model and can be easily retrieved through a corresponding SPARQL query. Another line automatically extracts ShEx or SHACL shapes by mining patterns from existing instance data~\cite{FERNANDEZALVAREZ2026102592}, or derives empirical ontology design patterns and probabilistic shapes from Wikidata usage~\cite{carriero2024empirical}; such approaches describe how the data is used and therefore risk propagating errors already present in it. Closest to our work, Álvarez-Fidalgo et al.~\cite{Alvarez2026} contrast existing EntitySchemas with an empirical profile of property usage, cardinalities, qualifiers and value distributions in Wikidata, and generate ranked recommendations for schema maintainers. They consider only frequent patterns and, as they note themselves, cannot distinguish widespread modelling errors from intended practice. Our approach also compares the existing constraints with patterns mined from the data, but every value and qualifier pattern, including rare ones, is reviewed by a domain expert; approved patterns become executable validation rules, and the decisions are recorded so that they can be revised. Errors in the data are thus reported by validation rather than absorbed into the constraints.

The paper is organized as follows: first, we introduce MathModDB, a research knowledge graph of mathematical models (Sec.~\ref{sec:MathModDB}). Subsequently, we outline the remodelling and the ontology mapping (Sec.~\ref{sec:Remodeling}). After that, we describe the import from OWL to the MaRDI portal and the reverse conversion back to OWL (Sec.~\ref{sec:Conversion}). We then present the validation of the knowledge graph with expert-approved rules, initialized from the original constraints and extended by mining (Sec.~\ref{sec:Validation}), and evaluate it on the live MaRDI portal (Sec.~\ref{sec:Evaluation}).

\section{MathModDB: a research knowledge graph of mathematical models}
\label{sec:MathModDB}

\begin{figure}[h]
    \centering
    \resizebox{\columnwidth}{!}{
\definecolor{nodefill}{HTML}{E5E7EB}
\definecolor{edge}{HTML}{1F2937}

\tikzset{
  ent/.style={
    rounded corners=5pt, minimum width=2.3cm, minimum height=1.1cm,
    align=center, text=edge, font=\sffamily\small\bfseries,
    draw=edge, fill=nodefill, line width=0.7pt,
    blur shadow={shadow blur steps=5, shadow xshift=0.6pt, shadow yshift=-0.6pt, shadow opacity=25}
  },
  rel/.style={
    -{Stealth[length=2.6mm,width=2mm]}, edge, line width=0.8pt
  },
  lab/.style={
    font=\sffamily\scriptsize\itshape, text=edge, fill=white, inner sep=1.5pt,
    fill opacity=0.9, text opacity=1
  }
}

\begin{tikzpicture}[x=1cm,y=1cm]

\node[ent] (ad) at (0,0)     {Academic\\Discipline};
\node[ent] (rp) at (4.2,0)   {Research\\Problem};
\node[ent]  (mm) at (8.4,0)   {Mathematical\\Model};
\node[ent]  (f)  at (12.6,0)   {Formula};
\node[ent]  (q)  at (16.8,0)  {Quantity};
\node[ent]  (qk) at (21,0)  {Quantity\\Kind};

\node[ent]   (ct) at (12.6,-3.6) {Computational\\Task};
\node[ent]    (pub) at (4.2,-3.6) {Publication};

\node[draw=edge, dashed, rounded corners=5pt, text=edge, font=\sffamily\scriptsize,
      minimum height=0.7cm, align=center, inner xsep=6pt] (any) at (0.4,-5.4) {any entity};

\draw[rel] (ad) -- node[lab,above=1pt] {contains} (rp);
\draw[rel] (rp) -- node[lab,above=1pt] {modelled by} (mm);
\draw[rel] (mm) -- node[lab,above=1pt] {contains*} (f);
\draw[rel] (f)  -- node[lab,above=1pt] {in defining formula} (q);
\draw[rel] (qk) -- node[lab,above=1pt] {specialized by} (q);

\draw[rel] (mm) -- node[lab,sloped,above=1pt] {used by} (ct);
\draw[rel] (ct) -- node[lab,right=2pt] {contains*} (f);
\draw[rel] (ct) -- node[lab,sloped,above=1pt] {contains**} (q);

\draw[rel, dashed, edge] (any.east) to[out=0,in=-120]
      node[lab,sloped,above=1pt,pos=0.45] {described by source} (pub.south);

\node[font=\sffamily\scriptsize, text=edge, anchor=north west, align=left] at (8.4,-5.2)
  {* contains formula \quad ** contains quantity};

\end{tikzpicture}}
    \caption{ Structure of the MathModDB ontology\protect\footnotemark}
    \label{fig:MathModDBOntology}
\end{figure}
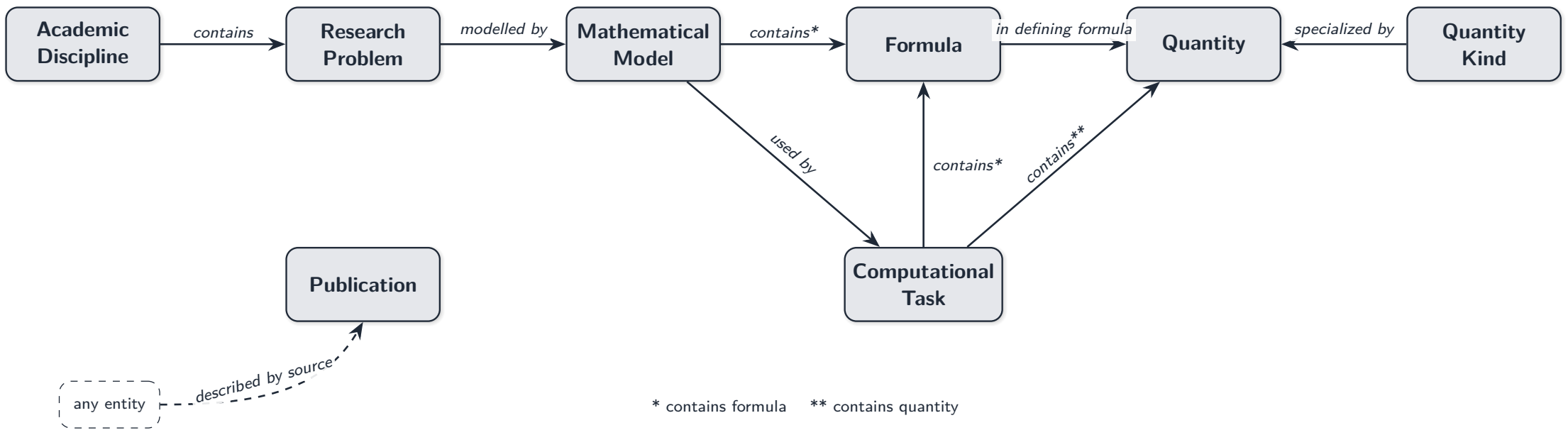

MathModDB is a research knowledge graph for the structured description of mathematical models, providing a unified representation of relations between mathematical assets. MathModDB was initially developed as an OWL ontology~\cite{Schembera2024}, authored using the Protégé ontology editor with stable releases published on GitHub and Zenodo and accompanied by Widoco-generated documentation\footnote{https://mardi4nfdi.github.io/MathModDB/}. Its current schema comprises eight classes for semantically rich descriptions of mathematical models in their specific research contexts: \textit{Academic Discipline}\footnote{Please note that the class \textit{Academic Discipline} was labeled \textit{Research Field} in the initial schema}, \textit{Research Problem}, \textit{Mathematical Model}, \textit{Formula}\footnote{Please note that the class \textit{Formula} was labeled \textit{Mathematical Formulation} in the initial schema}, \textit{Quantity}, \textit{Quantity Kind}, \textit{Computational Task}, and \textit{Publication}, along with semantic relations between them. Thus, the MathModDB data model, depicted in Fig.~\ref{fig:MathModDBOntology}, represents pathways from applications to the details of mathematical modeling~\cite{fiedler2026mathmoddbdatabasemathematicalmodels}: \textit{Academic Disciplines} contain \textit{Research Problems}, which are modelled by \textit{Mathematical Models}. The models contain \textit{Formulas}, which in turn contain \textit{Quantities}, typically specializations of \textit{Quantity Kinds}, closely linked to the QUDT vocabulary~\cite{QUDT2023}. Computational Tasks specify concrete problems derived from models by declaring which quantities serve as inputs, outputs, parameters or constants. Publications serve to provide bibliographic provenance.

MathModDB was subsequently extended by merging with MathAlgoDB, an ontology for mathematical algorithms, which was also migrated to the MaRDI portal. Together, the two databases make it possible to represent a key stage of the scientific workflow: the transition from an application problem, described abstractly and formally through a mathematical model, to its solution by a suitable numerical algorithm. Populated with concrete model data and mathematical algorithms, the two ontologies together evolved into a full knowledge graph~\cite{Schembera2025}.

In February 2025, MathModDB was migrated from its OWL-based representation into the Wikibase ecosystem~\cite{schembera_2025_CoRDI}, where it now constitutes a subgraph of the broader MaRDI knowledge graph~\cite{schubotz2023bravo}. The Wikibase technology stack offers several advantages: an active open-source development community, a large user base familiar with mathematical content~\cite{Scharpf2021}, and the ability to build upon existing knowledge from Wikimedia, Wikidata and other external sources. A key motivation for moving away from OWL is the seamless interlinking of model data with other resources within the MaRDI knowledge graph and beyond, in accordance with the LOD principles. The MaRDI knowledge graph integrates, among others, publication metadata from zbMATH Open and arXiv; software metadata from swMATH, which is now part of zbMATH Open; mathematical research data deposited on Zenodo; and formulas and functions from the NIST Digital Library of Mathematical Functions (DLMF). The migration required an ETL process (Extract, Transform, Load) that involved harmonizing class and property names and mapping them to existing MaRDI knowledge graph or Wikidata items, where applicable, and is described in the next section. Another reason for the migration is the availability of qualifiers in Wikibase -- a semantic feature essential for expressing relations such as \textit{assumptions} and \textit{constraints}. While such relations can in principle be modelled in OWL through workarounds such as the n-ary relation pattern or, in extensions such as OWL*, through statement-level annotations, these approaches require additional reification classes or non-standard tooling. 

\footnotetext{Adapted from Zenodo record \href{https://doi.org/10.5281/zenodo.21103710} {doi:10.5281/zenodo.21103710}}

As of November 2026, MathModDB comprises 235 mathematical models, 735 formulas, 833 quantities and over 21,000 statements, spanning 51 academic disciplines from, among many others, semiconductor physics~\cite{KopruckiEtalNUSOD26} to continuum mechanics. To illustrate the remodelling, the import and the validation, we use a single model from this range as a running example throughout the paper: the ``Plate with a hole: linear elasticity model'' (MaRDI QID \href{https://portal.mardi4nfdi.de/wiki/Item:Q6775296}{Q6775296}). Despite its compactness, it touches all aspects discussed in this paper: its formulas carry different roles, and it is linked to a weak formulation, a discretization and a computational task. Moreover, unlike most models in MathModDB, it was not part of the original OWL ontology but was added directly in the MaRDI portal after the import. It thus follows the target data model described in Sec.~\ref{sec:Remodeling} and illustrates the kind of post-import contribution that the validation in Sec.~\ref{sec:Validation} is designed for.

The model describes a linearly elastic concrete plate with a hole, a classical benchmark for the \textit{Research Problem} ``Strength of Materials'' (\href{https://portal.mardi4nfdi.de/wiki/Item:Q6775293}{Q6775293}) within the \textit{Academic Disciplines} ``Continuum Mechanics'' (\href{https://portal.mardi4nfdi.de/wiki/Item:Q6684700}{Q6684700}) and ``Materials Science'' (\href{https://portal.mardi4nfdi.de/wiki/Item:Q6775292}{Q6775292}). In the limit of an infinitely large plate, the stress field is known analytically as the ``Kirsch solution'' (\href{https://portal.mardi4nfdi.de/wiki/Item:Q6775598}{Q6775598}). The model originates from the model validation platform of NFDI4Ing\footnote{\url{https://github.com/BAMresearch/NFDI4IngModelValidationPlatform}}, where its numerical implementation is based on the FEniCSx software~\cite{baratta2023dolfinx} (\href{https://portal.mardi4nfdi.de/wiki/Item:Q1352797}{Q1352797}).

\section{Remodelling and ontology mapping}
\label{sec:Remodeling}

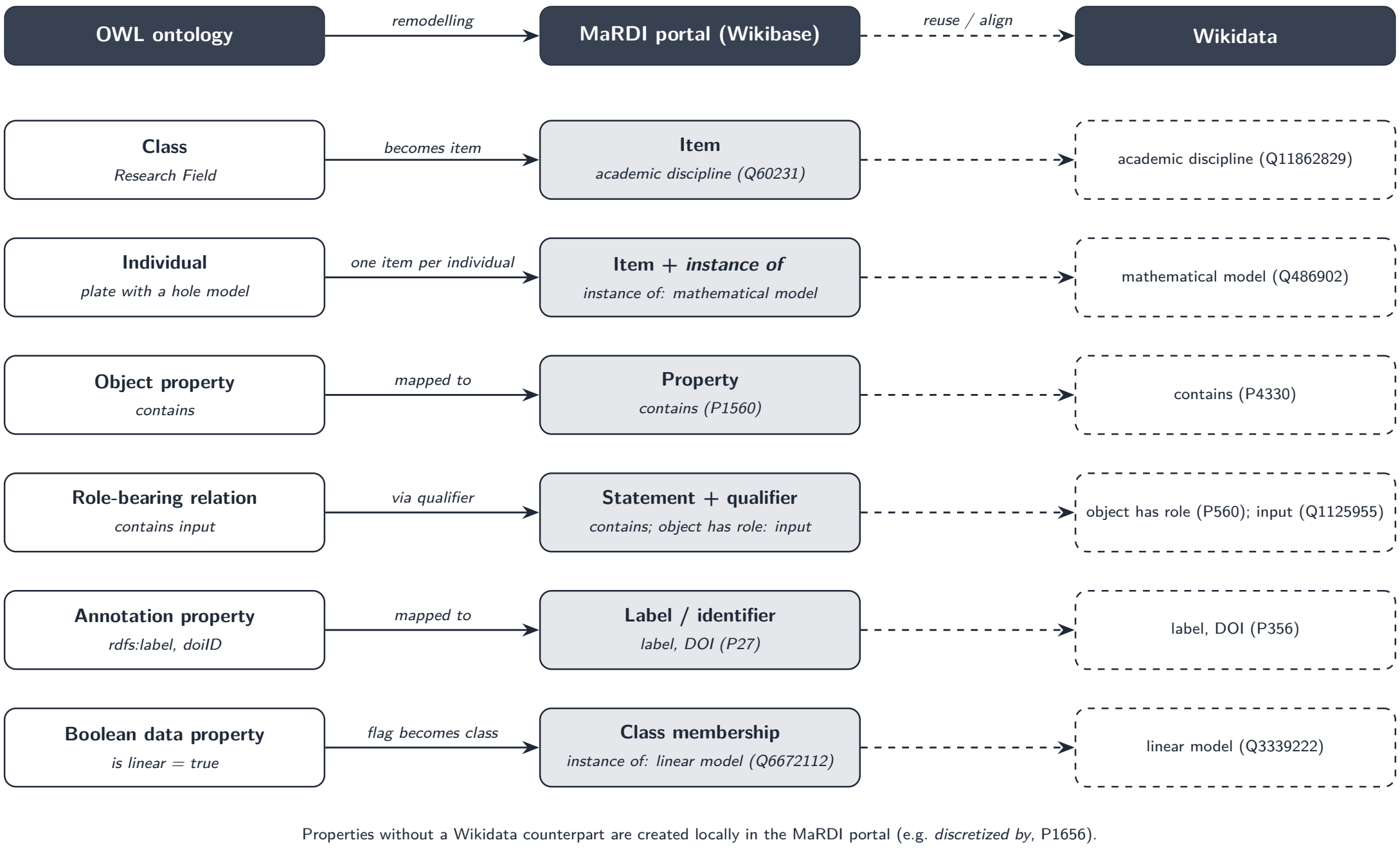
\begin{figure}[h]
    \centering
    \resizebox{\columnwidth}{!}{
\definecolor{mmfill}{HTML}{E5E7EB}
\definecolor{mmdark}{HTML}{374151}
\definecolor{mmedge}{HTML}{1F2937}

\tikzset{
  mbox/.style={
    rounded corners=5pt, minimum width=4.9cm, minimum height=1.2cm,
    align=center, text=mmedge, font=\sffamily, draw=mmedge, line width=0.7pt,
    fill=#1
  },
  mhead/.style={
    rounded corners=5pt, minimum width=4.9cm, minimum height=0.9cm,
    align=center, text=white, font=\sffamily\small\bfseries, fill=mmdark, draw=mmedge
  },
  mrel/.style={-{Stealth[length=2.6mm,width=2mm]}, mmedge, line width=0.8pt},
  mlab/.style={font=\sffamily\scriptsize\itshape, text=mmedge, fill=white, inner sep=1.5pt}
}

\def\mmrow#1#2#3#4#5#6#7#8{%
  \node[mbox=white]  (o#1) at (0,#2)  {{\footnotesize\bfseries #3}\\[-1pt]{\scriptsize\itshape #4}};
  \node[mbox=mmfill] (w#1) at (8.2,#2) {{\footnotesize\bfseries #5}\\[-1pt]{\scriptsize\itshape #6}};
  \node[mbox=white, dashed] (d#1) at (16.4,#2) {{\scriptsize #7}};
  \draw[mrel] (o#1) -- node[mlab,above=1pt] {#8} (w#1);
  \draw[mrel, dashed] (w#1) -- (d#1);
}

\begin{tikzpicture}[x=1cm,y=1cm]

\node[mhead] (hO) at (0,1.9)    {OWL ontology};
\node[mhead] (hW) at (8.2,1.9)  {MaRDI portal (Wikibase)};
\node[mhead] (hD) at (16.4,1.9) {Wikidata};
\draw[mrel] (hO) -- node[mlab,above=1pt] {remodelling} (hW);
\draw[mrel, dashed] (hW) -- node[mlab,above=1pt] {reuse / align} (hD);

\mmrow{0}{0}{Class}{Research Field}{Item}{academic discipline (Q60231)}{academic discipline (Q11862829)}{becomes item}
\mmrow{1}{-1.8}{Individual}{plate with a hole model}{Item + \textit{instance of}}{instance of: mathematical model}{mathematical model (Q486902)}{one item per individual}
\mmrow{2}{-3.6}{Object property}{contains}{Property}{contains (P1560)}{contains (P4330)}{mapped to}
\mmrow{3}{-5.4}{Role-bearing relation}{contains input}{Statement + qualifier}{contains; object has role: input}{object has role (P560); input (Q1125955)}{via qualifier}
\mmrow{4}{-7.2}{Annotation property}{rdfs:label, doiID}{Label / identifier}{label, DOI (P27)}{label, DOI (P356)}{mapped to}
\mmrow{5}{-9.0}{Boolean data property}{is linear = true}{Class membership}{instance of: linear model (Q6672112)}{linear model (Q3339222)}{flag becomes class}

\node[font=\sffamily\scriptsize, text=mmedge, anchor=north, align=center] at (8.2,-10.1)
  {Properties without a Wikidata counterpart are created locally in the MaRDI portal (e.g.\ \textit{discretized by}, P1656).};

\end{tikzpicture}}
    \caption{Mapping of OWL constructs to the MaRDI portal (Wikibase) and Wikidata.}
    \label{fig:mapping}
\end{figure}

This section describes the remodelling of MathModDB for representation in the MaRDI portal. Within the MaRDI portal, both OWL classes and OWL individuals are represented as items, with each individual linked to its class by an \textit{instance of} statement; properties represent relations between items, and qualifiers are used where needed to augment those relations. With the goal of achieving alignment with the broader linked data ecosystem, existing Wikidata items and properties are reused wherever possible; in each case an expert assessment was made to determine whether or not an existing Wikidata item or property was suitable for reuse. This mapping was established prior to the import of the MathModDB ontology into the MaRDI portal, with the knowledge graph continuing to evolve within that ecosystem since the import. Fig.~\ref{fig:mapping} gives an overview of how OWL constructs are mapped to the MaRDI portal and Wikidata; Tab.~\ref{tab:ClassMappingTable} shows the mapping from OWL classes to MaRDI portal items, where all OWL classes were mapped to items in the MaRDI portal that have a corresponding entry in Wikidata. As Wikidata is a community-maintained knowledge graph, however, there is no guarantee of item stability over time: for example, the \href{https://www.wikidata.org/wiki/Q131765007}{Wikidata item} originally used for \textit{computational task} was later deleted, requiring the creation of a replacement item to restore the link between the corresponding MaRDI portal item and its Wikidata counterpart.

\begin{table*}[h]
  \caption{Mapping OWL classes to Wikibase items in the MaRDI portal}
  \label{tab:ClassMappingTable}
  \begin{tabular}{cccc}
    \toprule
    OWL label & Wikidata/MaRDI label & Wikidata QID & MaRDI QID\\
    \midrule
    Research Field & academic discipline &\href{https://www.wikidata.org/wiki/Q11862829}{Q11862829} & \href{https://portal.mardi4nfdi.de/wiki/Item:Q60231}{Q60231}\\
    Research Problem & research problem & \href{https://www.wikidata.org/wiki/Q123578571}{Q123578571} &  \href{https://portal.mardi4nfdi.de/wiki/Item:Q6534292}{Q6534292}\\
    Mathematical Model & mathematical model & \href{https://www.wikidata.org/wiki/Q486902}{Q486902} & \href{https://portal.mardi4nfdi.de/wiki/Item:Q68663}{Q68663}\\
    Mathematical Formulation & formula & \href{https://www.wikidata.org/wiki/Q976981}{Q976981} & \href{https://portal.mardi4nfdi.de/wiki/Item:Q96183}{Q96183}\\
    Quantity & quantity & \href{https://www.wikidata.org/wiki/Q309314}{Q309314} & \href{https://portal.mardi4nfdi.de/wiki/Item:Q6534237}{Q6534237}\\
    Quantity Kind & quantity kind &\href{https://www.wikidata.org/wiki/Q110653654}{Q110653654} & \href{https://portal.mardi4nfdi.de/wiki/Item:Q6534245}{Q6534245}\\
    Publication & publication & \href{https://www.wikidata.org/wiki/Q732577}{Q732577} & \href{https://portal.mardi4nfdi.de/wiki/Item:Q56751}{Q56751}\\
    Computational Task & computational task &
    \href{https://www.wikidata.org/wiki/Q140136486}{Q140136486} &\href{https://portal.mardi4nfdi.de/wiki/Item:Q6534247}{Q6534247}\\
    \bottomrule
\end{tabular}
\end{table*}

\begin{table*}[h]
  \caption{Mapping OWL object properties to Wikibase properties in the MaRDI portal}
  \label{tab:ObjectPropMappingTable}
  \begin{tabular}{ccc}
    \toprule
    label & Wikidata PID & MaRDI PID\\
    \midrule
    contains & \href{https://www.wikidata.org/wiki/Property:P4330}{P4330} & \href{https://portal.mardi4nfdi.de/wiki/Property:P1560}{P1560}\\    
    used by & 
    \href{https://www.wikidata.org/wiki/Property:P1535}{P1535} & 
    \href{https://portal.mardi4nfdi.de/wiki/Property:P147}{P147}\\
    described by (source) & 
    \href{https://www.wikidata.org/wiki/Property:P1343}{P1343} & 
    \href{https://portal.mardi4nfdi.de/wiki/Property:P286}{P286}\\
    specialized by & N/A & 
    \href{https://portal.mardi4nfdi.de/wiki/Property:P1684}{P1684}\\
    assumes & N/A & 
    \href{https://portal.mardi4nfdi.de/wiki/Property:P1674}{P1674}\\
    approximated by & N/A & 
    \href{https://portal.mardi4nfdi.de/wiki/Property:P1655}{P1655}\\
    discretized by & N/A & 
    \href{https://portal.mardi4nfdi.de/wiki/Property:P1656}{P1656}\\
    linearized by & N/A & 
    \href{https://portal.mardi4nfdi.de/wiki/Property:P1657}{P1657}\\
    modelled by & N/A & 
    \href{https://portal.mardi4nfdi.de/wiki/Property:P1513}{P1513}\\
    nondimensionalized by & N/A & 
    \href{https://portal.mardi4nfdi.de/wiki/Property:P1658}{P1658}\\
    has weak formulation & N/A & 
    \href{https://portal.mardi4nfdi.de/wiki/Property:P1736}{P1736}\\
    \bottomrule
\end{tabular}
\end{table*}

\paragraph*{Object properties}  The individual MathModDB items are interconnected through various object properties, the most important of which are represented by the arrows in Fig.~\ref{fig:MathModDBOntology}. However, several object properties specific to applied mathematics -- such as \textit{discretized by} and \textit{assumes} -- lack a Wikidata counterpart, necessitating the creation of new MaRDI portal properties, as shown in Tab.~\ref{tab:ObjectPropMappingTable}. 

Several of these object properties are further specified using MaRDI portal qualifiers. For instance, the statement \textit{described by source} may optionally carry the qualifier \textit{object has role} (\href{https://portal.mardi4nfdi.de/wiki/Property:P560}{P560}) with values such as review, use, invention, documentation, science project, 
analysis, or application -- reflecting the specific role a source plays in relation to the described item, independent of whether the source itself is a scholarly article, conference paper, chapter, monograph, thesis, dissertation, book, or a report. Likewise, a research problem, academic discipline, or mathematical model may be \textit{specialized by} (\href{https://portal.mardi4nfdi.de/wiki/Property:P1684}{P1684}) another entity of the same type, optionally qualified with \textit{assumes} (\href{https://portal.mardi4nfdi.de/wiki/Property:P1674}{P1674}) when the specialization introduces an additional assumption.

\begin{table*}[h]
  \caption{Roles of formulas (upper part) and quantities (lower part) used in Wikibase qualifiers in the MaRDI portal for mathematical models or computational tasks, respectively. Note that the list is not exhaustive and may be extended in future work as required by the community.}
  \label{tab:QualModelTaskMappingTable}
  \begin{tabular}{ccc}
    \toprule
    label & Wikidata QID & MaRDI QID\\
    \midrule
    governing equation & \href{https://www.wikidata.org/wiki/Q3730895}{Q3730895} & \href{https://portal.mardi4nfdi.de/wiki/Item:Q7270342}{Q7270342}\\
    boundary condition & \href{https://www.wikidata.org/wiki/Q18382796}{Q18382796} & \href{https://portal.mardi4nfdi.de/wiki/Item:Q6534259}{Q6534259}\\
    constraint condition & \href{https://www.wikidata.org/wiki/Q16969345}{Q16969345} & \href{https://portal.mardi4nfdi.de/wiki/Item:Q6534262}{Q6534262}\\
    coupling condition & N/A & \href{https://portal.mardi4nfdi.de/wiki/Item:Q6534266}{Q6534266}\\
    initial condition & \href{https://www.wikidata.org/wiki/Q18351510}{Q18351510} & \href{https://portal.mardi4nfdi.de/wiki/Item:Q6534264}{Q6534264}\\
    final condition & N/A & \href{https://portal.mardi4nfdi.de/wiki/Item:Q6534267}{Q6534267}\\
    computational domain & N/A & \href{https://portal.mardi4nfdi.de/wiki/Item:Q6775579}{Q6775579}\\
    definition & \href{https://www.wikidata.org/wiki/Q101072}{Q101072} & \href{https://portal.mardi4nfdi.de/wiki/Item:Q7268735}{Q7268735}\\
    analytical solution & N/A & \href{https://portal.mardi4nfdi.de/wiki/Item:Q6775641}{Q6775641}\\
    strong formulation & N/A & \href{https://portal.mardi4nfdi.de/wiki/Item:Q6775640}{Q6775640}\\
    weak formulation &  \href{https://www.wikidata.org/wiki/Q9993851}{Q9993851} & \href{https://portal.mardi4nfdi.de/wiki/Item:Q6775618}{Q6775618}\\
    \midrule
    input & \href{https://www.wikidata.org/wiki/Q1125955}{Q1125955} & \href{https://portal.mardi4nfdi.de/wiki/Item:Q6480299}{Q6480299}\\
    output & \href{https://www.wikidata.org/wiki/Q778569}{Q778569} & \href{https://portal.mardi4nfdi.de/wiki/Item:Q6480295}{Q6480295}\\
    objective (function) & \href{https://www.wikidata.org/wiki/Q4503723}{Q4503723} & \href{https://portal.mardi4nfdi.de/wiki/Item:Q6534255}{Q6534255}\\
    parameter & \href{https://www.wikidata.org/wiki/Q1413083}{Q1413083} & \href{https://portal.mardi4nfdi.de/wiki/Item:Q6480341}{Q6480341}\\
    constant & \href{https://www.wikidata.org/wiki/Q188248}{Q188248} & \href{https://portal.mardi4nfdi.de/wiki/Item:Q6480317}{Q6480317}\\
    \bottomrule
  \end{tabular}
\end{table*}

The same \textit{object has role} (\href{https://portal.mardi4nfdi.de/wiki/Property:P560}{P560}) property is also used to qualify the key components of mathematical models: formulas, typically representing (differential or other) equations. Within a model or a computational task, it is useful to assign each equation a specific role, such as governing equation, initial condition, or boundary condition. Tab.~\ref{tab:QualModelTaskMappingTable} shows the resulting mapping of OWL object properties to qualifiers for \textit{Mathematical Model} and \textit{Computational Task} (rows 1--11). 

Within the context of the above-mentioned running example \textit{Plate with a hole: linear elasticity model} (\href{https://portal.mardi4nfdi.de/wiki/Item:Q6775296}{Q6775296}), it can be seen in the portal that the model contains its formulas via \textit{contains} (\href{https://portal.mardi4nfdi.de/wiki/Property:P1560}{P1560}) statements qualified by \textit{object has role} (\href{https://portal.mardi4nfdi.de/wiki/Property:P560}{P560}): the Cauchy momentum equation (\href{https://portal.mardi4nfdi.de/wiki/Item:Q6775585}{Q6775585}) and the plane stress (\href{https://portal.mardi4nfdi.de/wiki/Item:Q6775590}{Q6775590}) have the role \textit{governing equation}, and the conditions on the lower, left and outer boundaries have the role \textit{boundary condition} while other equations specify the \textit{computational domain}. Finally, the three Kirsch equations mentioned above carry the role-bearing qualifier \textit{analytical solution}. The model is linked to its weak formulation via \textit{has weak formulation} (\href{https://portal.mardi4nfdi.de/wiki/Property:P1736}{P1736}), which in turn is \textit{discretized by} (\href{https://portal.mardi4nfdi.de/wiki/Property:P1656}{P1656}) a finite-element discretization (\href{https://portal.mardi4nfdi.de/wiki/Item:Q6775736}{Q6775736}). Note that the role \textit{weak formulation} marks a formula within a model, whereas the property \textit{has weak formulation} links a model to a separate model representing its weak formulation, as in this example.

Moreover, within a computational task, the quantities involved can also be assigned a specific role, such as input, output, parameter, or constant, likewise using the \textit{object has role} (\href{https://portal.mardi4nfdi.de/wiki/Property:P560}{P560}) property (rows 12--16 of Tab.~\ref{tab:QualModelTaskMappingTable}). 
For our example of the ``plate with a hole: linear elasticity'' model, the associated computational task is named ``plate with a hole: analytical solutions'' (\href{https://portal.mardi4nfdi.de/wiki/Item:Q6775627}{Q6775627}). There, the Kirsch equations for shear, tangential, and radial stress are marked as ``analytical solutions'', with the corresponding tensor components designated as \textit{output} while the Cartesian coordinates $x$ and $y$ serve as \textit{input}. Finally, the radius of the hole as well as the mechanical load are considered here as \textit{parameters}.

\begin{table*}[h]
  \caption{Mapping OWL annotation properties to properties in Wikidata and in the MaRDI portal}
  \label{tab:AnnotPropMappingTable}
  \begin{tabular}{ccc}
    \toprule
    OWL label & Wikidata label (PID) & MaRDI label (PID)\\
    \midrule
    rdfs:label & label  & label\\
    dcterms:description & description & description\\
    skos:altLabel & also known as & also known as\\
    rdfs:comment & N/A & description (\href{https://portal.mardi4nfdi.de/wiki/Property:P1459}{P1459})\\
    arxivID & arXiv ID (\href{https://www.wikidata.org/wiki/Property:P818}{P818}) & arXiv ID (\href{https://portal.mardi4nfdi.de/wiki/Property:P21}{P21})\\
    doiID & DOI (\href{https://www.wikidata.org/wiki/Property:P356}{P356}) & DOI (\href{https://portal.mardi4nfdi.de/wiki/Property:P27}{P27})\\
    rdfs:seeAlso & N/A & related URL (\href{https://portal.mardi4nfdi.de/wiki/Property:P1690}{P1690})\\
    rdfs:seeAlso & described at URL (\href{https://www.wikidata.org/wiki/Property:P973}{P973}) & described at URL (\href{https://portal.mardi4nfdi.de/wiki/Property:P104}{P104})\\
    qudtID & QUDT quantity kind ID (\href{https://www.wikidata.org/wiki/Property:P8393}{P8393}) & QUDT quantity kind ID  (\href{https://portal.mardi4nfdi.de/wiki/Property:P1654}{P1654})\\
    zbmathID & zbMATH Open document ID (\href{https://www.wikidata.org/wiki/Property:P894}{P894}) &  zbMATH Open document ID  (\href{https://portal.mardi4nfdi.de/wiki/Property:P225}{P225})\\
    wikidataID & N/A & Wikidata QID (\href{https://portal.mardi4nfdi.de/wiki/Property:P12}{P12})\\
    \bottomrule
\end{tabular}
\end{table*}

\paragraph*{Annotation properties} In addition to the object properties, MathModDB's OWL annotation properties -- used to attach metadata such as labels and descriptions -- also require a corresponding mapping to MaRDI portal properties. Tab.~\ref{tab:AnnotPropMappingTable} shows the mapping from OWL annotation properties to MaRDI portal properties. For URL-valued properties, \textit{described at URL} is used when the linked resource directly describes the item, while \textit{related URL} is used for resources with related but non-defining content.

\paragraph*{Data properties} Beyond the object and annotation properties, MathModDB's OWL data properties -- which attach literal-valued characteristics such as boolean flags to entities -- must likewise be mapped to the MaRDI portal entities. Tab.~\ref{tab:DataPropertiesMappingTable} shows a representative subset of the mapped data properties. Several boolean OWL data properties, such as \textit{is deterministic}, \textit{is dimensionless}, and \textit{is linear}, expand to multiple Wikibase items in the MaRDI portal, since a separate item-based distinction must be introduced for each entity type the property applies to (formula, model, quantity, and quantity kind). This one-to-many mapping reflects a fundamental representational difference between OWL's property-based encoding and Wikibase's item-centric data model.
For example, our \textit{plate with a hole} model is an instance of \textit{linear model} (\href{https://portal.mardi4nfdi.de/wiki/Item:Q6672112}{Q6672112}), \textit{static model} (\href{https://portal.mardi4nfdi.de/wiki/Item:Q6672084}{Q6672084}) and \textit{continuous-space model} (\href{https://portal.mardi4nfdi.de/wiki/Item:Q6672089}{Q6672089}). This is the representation that replaces the OWL flags \textit{is linear}, \textit{is dynamic} and \textit{is space-continuous}: instead of boolean values, class memberships are used to express the characteristics of the model.

\begin{table*}[h]
  \caption{Mapping boolean OWL data properties to items in Wikidata and in the MaRDI portal. Note that the list is not complete but lists only a few examples.}
  \label{tab:DataPropertiesMappingTable}
  \begin{tabular}{ccc}
    \toprule
    OWL label & Wikidata label (QID) & MaRDI (QID)\\
    \midrule
    is mathematical constant &  mathematical constant (\href{https://www.wikidata.org/wiki/Q186509}{Q186509}) & mathematical constant (\href{https://portal.mardi4nfdi.de/wiki/Item:Q186509}{Q186509})\\
    is physical constant &  physical constant (\href{https://www.wikidata.org/wiki/Q173227}{Q173227}) &  physical constant (\href{https://portal.mardi4nfdi.de/wiki/Item:Q6534290}{Q6534290})\\
    is chemical constant & N/A & chemical constant (\href{https://portal.mardi4nfdi.de/wiki/Item:Q6672074}{Q6672074})\\
    is deterministic & N/A & deterministic formula  (\href{https://portal.mardi4nfdi.de/wiki/Item:Q6672075}{Q6672075})\\
     & N/A & deterministic model  (\href{https://portal.mardi4nfdi.de/wiki/Item:Q6672076}{Q6672076})\\
     & N/A & deterministic quantity  (\href{https://portal.mardi4nfdi.de/wiki/Item:Q6775543}{Q6775543})\\
     & N/A & deterministic quantity kind  (\href{https://portal.mardi4nfdi.de/wiki/Item:Q6775544}{Q6775544})\\
     is dimensionless & N/A & dimensionless formula (\href{https://portal.mardi4nfdi.de/wiki/Item:Q6672079}{Q6672079})\\
     & N/A & dimensionless model (\href{https://portal.mardi4nfdi.de/wiki/Item:Q6672080}{Q6672080})\\
     & dimensionless quantity (\href{https://www.wikidata.org/wiki/Q126818}{Q126818}) & dimensionless quantity (\href{https://portal.mardi4nfdi.de/wiki/Item:Q6482820}{Q6482820})\\
     & N/A & dimensionless quantity kind (\href{https://portal.mardi4nfdi.de/wiki/Item:Q6672113}{Q6672113})\\
     is linear & linear equation (\href{https://www.wikidata.org/wiki/Q484637}{Q484637}) & linear formula (\href{https://portal.mardi4nfdi.de/wiki/Item:Q6672107}{Q6672107})\\
     & linear model (\href{https://www.wikidata.org/wiki/Q3339222}{Q3339222}) & linear model (\href{https://portal.mardi4nfdi.de/wiki/Item:Q6672112}{Q6672112})\\
     & N/A & linear task (\href{https://portal.mardi4nfdi.de/wiki/Item:Q6672085}{Q6672085})\\
     is time-continuous & N/A &  continuous-time formula (\href{https://portal.mardi4nfdi.de/wiki/Item:Q6672090}{Q6672090})\\
     & N/A & continuous-time model (\href{https://portal.mardi4nfdi.de/wiki/Item:Q6672091}{Q6672091})\\
     & N/A & continuous-time quantity (\href{https://portal.mardi4nfdi.de/wiki/Item:Q6775540}{Q6775540})\\
     & N/A & continuous-time quantity kind (\href{https://portal.mardi4nfdi.de/wiki/Item:Q6775541}{Q6775541})\\
     & N/A & continuous-time task (\href{https://portal.mardi4nfdi.de/wiki/Item:Q6775542}{Q6775542})\\
     \bottomrule
\end{tabular}
\end{table*}

\section{Conversion between OWL and the MaRDI Portal}
\label{sec:Conversion}

\begin{figure}
     \centering
     \includegraphics[width=0.75\linewidth]{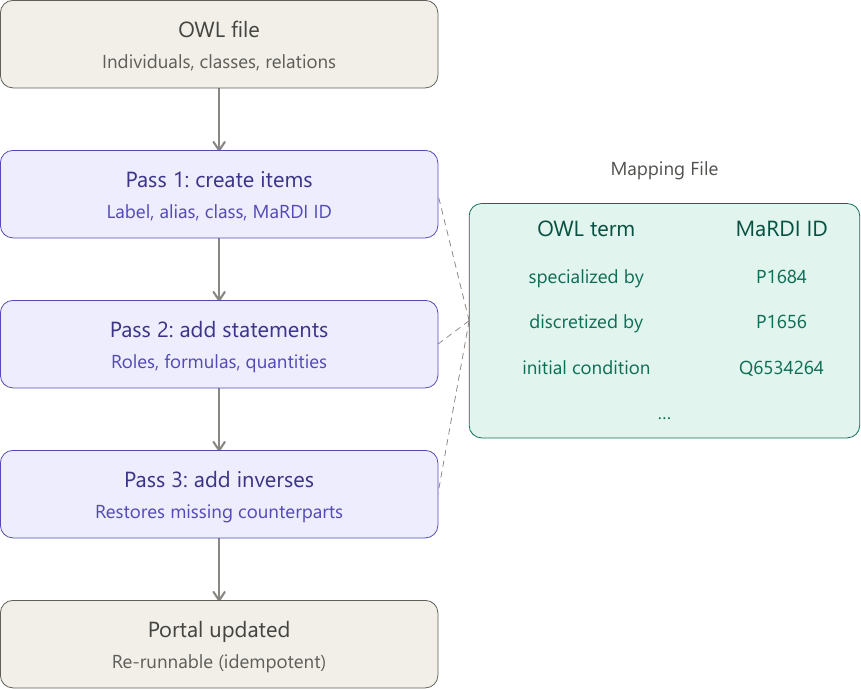}
     \caption{The workflow of the import process from OWL to the Wikibase MaRDI portal. The green box on the right side refers to the manually prepared mapping file.}
     \label{fig:importWorkflow}
 \end{figure}

The import of MathModDB into the MaRDI portal, which applies the mapping presented in the previous section, is carried out by the MathModDB-Importer\footnote{\url{https://github.com/MaRDI4NFDI/MathModDB-Importer}}, a Python tool that reads the MathModDB OWL file and writes the corresponding entities to the MaRDI portal through its Wikibase API using WikibaseIntegrator\footnote{\url{https://github.com/LeMyst/WikibaseIntegrator}}. The tool operates in three passes over the ontology, which are shown in Fig.~\ref{fig:importWorkflow} and described here. The conversion in the opposite direction is outlined at the end of this section.

\paragraph*{Items} In the first pass, the OWL file is parsed and every named individual is collected together with the information needed to build a portal item: its class, labels and aliases, short and long descriptions, external identifiers, defining formula and symbol definitions, the boolean characteristics attached to it, and its relations to other individuals. The importer then creates one Wikibase item per individual, setting its label, aliases and description (in English; this can be complemented by additional languages, as Wikibase supports this natively). It then attaches the statements that identify it as a MathModDB entity, namely its \textit{instance of} class, its \textit{MaRDI profile type} and a \textit{community} statement marking it as part of MathModDB.
The portal identifier of each item is stored back in the OWL file as a \textit{MaRDIID} annotation, so that a later run recognizes the individual and reuses its existing item instead of creating a duplicate. This makes the import idempotent and allows the knowledge graph to be updated by simply re-running the tool.

\paragraph*{Statements} The second pass attaches the remaining statements to each item. Direct object properties are added as plain statements, while the role-bearing relations are reconstructed using qualifiers as shown in Tab.~\ref{tab:QualModelTaskMappingTable}: a \textit{contains} relation such as \textit{contains input} becomes a \textit{contains} statement qualified by \textit{object has role}, and a \textit{described-by} relation becomes a \textit{described by source} statement qualified by the corresponding role of a literature reference. A defining formula is stored together with its symbols, each symbol being linked to the quantity it represents whenever that quantity also exists as an item. In that case, the redundant \textit{contains} statement is omitted.
External identifiers and long descriptions are added directly, and the boolean characteristics are not stored as truth values but translated into additional \textit{instance of} statements pointing to a specialized class, so that a linear model is recorded as an instance of \textit{linear model}.

\paragraph*{Inverses} The third pass normalizes the direction of inverse relations. In OWL, a relation and its inverse are linked by \textit{owl:inverseOf}, so a relation stated in either direction is available to a reasoner. Since Wikibase performs no inference, the importer fixes one direction per pair and rewrites every relation stated in the other. If Wikidata already provides a property for one of the two directions, that direction is kept, so the portal stays aligned with Wikidata and queries can be shared between the two. Otherwise, the importer keeps the direction that follows the hierarchy \textit{Academic Discipline} $>$ \textit{Research Problem} $>$ \textit{Mathematical Model} $>$ \textit{Formula} $>$ \textit{Quantity} from top to bottom, so that each item links to the more specific items below it and the portal can be browsed from general to specific. For example, a \textit{specializes} relation becomes a \textit{specialized by} statement on the target item, and the \textit{specializes} direction is not stored. The other direction is still available through SPARQL. All correspondences between OWL terms and portal identifiers used in these passes are read from a configuration file, and the MathModDB-Importer tool offers a dry-run mode that reports the items and statements it would create without modifying the portal.

\paragraph*{Running Example}
Originally, the \textit{plate with a hole} models were not part of the OWL ontology; they were entered manually in the portal some time after the import and follow the same structure. 
Had they been part of the ontology, the first pass would have created their items with labels, descriptions and the \textit{instance of} statements for \textit{mathematical model} and their characteristics.
The second pass would have added the qualified \textit{contains} statements for their formulas and the links to their weak formulation, discretizations, and computational tasks.
Finally, the third pass would have handled the link to their research problem: 
in OWL, this relation could be stated from the model's side as \textit{plate with a hole: linear elasticity model} $\rightarrow$ \textit{models} $\rightarrow$ \textit{plate with a hole}. 
Since the portal keeps only one direction of such a pair, the importer would have written the statement \textit{modelled by} (P1513) on the research problem instead, i.e.\ \textit{plate with a hole} $\rightarrow$ \textit{modelled by} $\rightarrow$ \textit{plate with a hole: linear elasticity model}, and dropped the \textit{models} direction. 
This corresponds to the representation of the relation in the MaRDI portal. 

\paragraph*{Remarks} While O2WB~\cite{dobriy2023o2wb} offers a generic command-line tool for reusing ontologies in Wikibase, it is designed to migrate the schema-level structure of an ontology and does not address the import of populated instance data, which is central to MathModDB, an existing knowledge graph already populated with models, tasks and quantities. Moreover, O2WB's automatically computed mapping follows a generic structural translation of OWL constructs into Wikibase entities and properties, and does not accommodate the domain-specific remodelling decisions required for MathModDB (see also Sec.~\ref{sec:Remodeling}).

This importer design provided the groundwork for the analogous import of MathAlgoDB\footnote{\href{https://mathalgodb.mardi4nfdi.de/static/widoco/v1/index-en.html}{MathAlgoDB Widoco documentation}, \href{https://github.com/MaRDI4NFDI/MathAlgoDB}{MathAlgoDB GitHub repository}.}, the MaRDI knowledge graph of mathematical algorithms, also from OWL to the MaRDI portal.

\paragraph*{Export back to OWL}
The import is complemented by a conversion in the opposite direction, so that MathModDB also remains available as an OWL ontology, for example for terminology services widely used across the NFDI. In a joint incubator project of MaRDI and TS4NFDI\footnote{\url{https://terminology.services.base4nfdi.de/}} (March--September 2026), MathModDB was integrated into the TS4NFDI suite of terminology services. The Wikibase-ts-convert tool\footnote{\url{https://github.com/ts4nfdi/Wikibase-ts-convert/tree/main/pipelines/mathmoddb}} reads the MathModDB subgraph via SPARQL and converts it into OWL, with items as individuals and qualifiers as axiom annotations, so that the 5,772 qualified statements are preserved. The portal remains the single master copy: whenever MathModDB changes, the OWL file is generated weekly and published to the MaRDI GitHub repository, from where the terminology services pick it up. Since the converter is not specific to MathModDB, it can be reused for other Wikibase-based knowledge graphs.

\section{Validation of the knowledge graph with expert-approved rules}
\label{sec:Validation}

Following the import process of the OWL ontology into Wikibase, as described in the previous section, a fundamental property of the source representation is lost: OWL's axioms no longer constrain how the data may evolve. Wikibase permits any statement to reference any item, and by design, it does not answer formal questions about whether that statement is semantically meaningful. For instance, the original (OWL) ontology enforced that a mathematical model \textit{contains} only another mathematical model or a formula, or that a mathematical model could be \textit{discretized by} another mathematical model, see Tab.~\ref{tab:MathematicalModelConstraints}. For the other classes (formulas, quantities, etc.), similar tables can be found in the supplementary information. 

Preserving the ontological rigor of MathModDB, previously enforced through OWL, therefore requires an explicit validation layer external to the data model itself. In this section, we describe how the constraints were first expressed as EntitySchemas and then turned into SPARQL-based rules that are extended by mining; the results are reported in Sec.~\ref{sec:Evaluation}. Unlike the one-time import, validation is iterative; the rules must be kept in sync with the evolving ontology and knowledge graph.

In total, seven ShEx schemas were developed, one for each class of the MathModDB ontology except \textit{Publication}. Listing~\ref{lst:shexE9} shows an excerpt of the ShEx schema for mathematical models -- the central class in the ontology. Corresponding schemas for the remaining classes (formulas, quantities, etc.) are provided in the supplementary information. The excerpt illustrates how ShEx expresses value-dependent constraints on a single property. The \textit{contains} statement (\href{https://portal.mardi4nfdi.de/wiki/Property:P1560}{P1560}) may point either to a formula or to another mathematical model (in case of a composite model). This branching is expressed in ShEx as a disjunction of two shapes, \textit{containsFormulaStatement} and \textit{containsModelStatement}. A formula-valued \textit{contains} statement might specify \textit{object has role}~(\href{https://portal.mardi4nfdi.de/wiki/Property:P560}{P560}), restricted to a closed set of roles, described in Sec.~\ref{sec:Remodeling} (see also Tab.~\ref{tab:QualModelTaskMappingTable}). Optionally, one may specify a \textit{series ordinal}~(\href{https://portal.mardi4nfdi.de/wiki/Property:P146}{P146}) ranking the importance of each formula when several formulas jointly define the model. 

\begin{table*}[h]
  \caption{Constraints for class ``Mathematical Model'' (\href{https://portal.mardi4nfdi.de/wiki/EntitySchema:E9}{EntitySchema E9}).}
  \label{tab:MathematicalModelConstraints}
  \begin{tabular}{ccc}
    \toprule
    Subject & Predicate & Object\\
    \midrule
    mathematical model & approximated by & mathematical model\\
                       & assumes & formula\\
                       & contains & mathematical model\\
                       & contains & formula\\
                       & described by source & publication\\
                       & discretized by & mathematical model\\
                       & linearized by & mathematical model\\
                       & specialized by & mathematical model\\
                       & used by & computational task\\
    \bottomrule                   
   \end{tabular}
\end{table*}

\begin{lstlisting}[caption={Excerpt of the ShEx schema (EntitySchema E9) for \textit{mathematical model}, showing the disjunctive shape used to validate the \textit{contains} property (P1560).}, label={lst:shexE9}]
<mathematicalModel> EXTRA wdt:P31 ... {
  # instance of: mathematical model
  wdt:P31   [ wd:Q68663 ] ;          
  # contains (zero or more)
  p:P1560   @<containsStatement> * ; 
  ...
}

# The value of "contains" is either another model or a formula.
<containsStatement> ( @<containsModelStatement> 
OR @<containsFormulaStatement> )

# Branch 1: model-valued -- no qualifier expected.
<containsModelStatement> {
  ps:P1560  @<mathematicalModelRef> ;
}

# Branch 2: formula-valued -- role qualifier permitted.
<containsFormulaStatement> EXTRA ps:P1560 {
  ps:P1560  @<formulaRef> ;
  # has role
  pq:P560   [ wd:Q6775641 wd:Q6534259 ... ] * ;
  # series ordinal
  pq:P146   LITERAL ?                             
}
\end{lstlisting}

For our running example of the \textit{plate with a hole} model, the EntitySchema for mathematical models accepts the plate's formula-valued \textit{contains} statements with a \textit{boundary condition} role, but would reject the same role on a model-valued \textit{contains} statement, a kind of error that standard Wikibase property constraints alone cannot detect. 
Since this model was added after the import, it is also an example of the post-import contributions that validation must cover.

Because the MathModDB knowledge graph is a subgraph of the broader MaRDI knowledge graph, we need mechanisms to perform validation exclusively on entities originating from the MathModDB knowledge graph, which are tagged by the statement \textit{community: MathModDB}. The SPARQL Query in Listing~\ref{lst:queryMM} illustrates this approach, demonstrating how all mathematical models belonging to the MathModDB knowledge graph can be retrieved. This design grants flexibility in defining constraints specific to MathModDB entities, while avoiding interference with the data modeling conventions applied to items of the same type that originate outside MathModDB but reside within the MaRDI knowledge graph. 

\begin{lstlisting}[caption={SPARQL query to get all mathematical models that belong to MathModDB}, label={lst:queryMM}]
PREFIX wd: <https://portal.mardi4nfdi.de/entity/>  
PREFIX wdt: <https://portal.mardi4nfdi.de/prop/direct/>   
SELECT ?item WHERE {  
    # all mathematical models  
    ?item wdt:P31 wd:Q68663;  
    # that belong to MathModDB   
    wdt:P1495 wd:Q6534265.   
} 
\end{lstlisting}

\paragraph*{Initial Rules}
Although the EntitySchemas express the intended constraints, they proved hard to act on and hard to maintain. Even when all MathModDB items of a class are validated in one run, the validation results state per item whether it conforms to the shape, and the reason for a failure is given as a trace through nested and disjunctive shapes rather than as the offending statement. Maintenance is the larger obstacle: a shape is a single hand-written unit, in which an individual constraint cannot be switched off, attributed to a decision or counted separately, and adding an allowed value means editing a nested expression. This makes it hard to see which properties are checked and to extend the constraints systematically as the data evolves, for instance from patterns mined from the data.

We therefore manually translated the schemas into 57 SPARQL-based rules, grouped into one query per class, that return one row per violation: the item, the offending value, the violated rule and a human-readable explanation. Each rule is thus a SPARQL query of the same form as Wikidata's complex constraints\footnote{\url{https://www.wikidata.org/wiki/Template:Complex_constraint}}, which return the violating items of a single constraint. This output mirrors the structure of a SHACL validation report (focus node, value, source constraint, message) and allows violations to be counted per rule. SHACL would be a natural alternative, but it is not supported natively by Wikibase and, as Ferranti et al.~\cite{Ferranti2024} show for Wikidata's property constraints, SHACL-Core alone is not expressive enough for all constraint types; we therefore express the rules directly in SPARQL, which corresponds to SHACL-SPARQL and keeps the output compatible with SHACL validation reports. Per class, the rule set comprises 4 rules for academic disciplines, 4 for research problems, 10 for mathematical models, 13 for formulas, 12 for computational tasks, 8 for quantities and 6 for quantity kinds. The rules fall into five kinds: 38 restrict the class of a value (e.g.\ the value of \textit{contains} must be a formula or a mathematical model), 15 restrict the values of a qualifier (e.g.\ the roles allowed in \textit{object has role}), two require a literal value, one requires two properties to appear together (\textit{defining formula} and \textit{in defining formula}), and one forbids a value class (a quantity kind must not be specialized by another quantity kind).

Wikibase property constraints (P2302 on Wikidata, P1608 on the MaRDI portal), checked by the WikibaseQualityConstraints extension~\cite{WikibaseQualityConstraints}, can express several of these kinds, e.g.\ value-type, single-value and item-requires-statement constraints. Standard property constraints, however, are attached to a property and apply to all of its uses, whereas our constraints are scoped to a property within one class of MathModDB items. First, the same property admits different values depending on the class of the item, as \textit{contains} does for formulas and mathematical models. Second, properties such as \textit{contains} are shared with the rest of the MaRDI knowledge graph, where they may legitimately be used differently; a property constraint strict enough for MathModDB would flag those uses, and one loose enough for all of them would no longer check MathModDB. Standard property constraints cannot be restricted to items with \textit{community: MathModDB} (P1495: Q6534265), since they only allow individual items to be listed as exceptions. Moreover, neither forbidden value classes nor required properties per class can be expressed as standard property constraints. This class- and community-specific scope was the reason for expressing the original constraints as EntitySchemas rather than as property constraints. On the MaRDI portal, the WikibaseQualityConstraints extension is installed, but as of December 2026 only a single property carries a property constraint, none of the properties used by MathModDB.

Wikidata additionally supports complex constraints, arbitrary SPARQL queries attached to a talk page whose violations a bot reports daily. They overcome the limitations above: they can be scoped to a class and to the MathModDB community, and every kind of our rules can be expressed as one. The difference therefore lies in the workflow rather than in expressiveness. A complex constraint is a query embedded in wiki template syntax and evaluated by an external bot, a community convention rather than a feature of the Wikibase software, and it is not set up on the MaRDI portal. Our rules, in contrast, are kept in a structured rule set with their origin and decision history, from which plain SPARQL queries are generated; these queries run on any SPARQL endpoint and can be extended by mining. They can also be published as complex constraints, as standard property constraints for those rules that hold for all uses of a property, or as SHACL-SPARQL shapes. The rule set thus remains the single source of truth, and the various constraint formats become possible outputs rather than alternatives to it.

\paragraph*{Dynamic Rules}

To extend the initial rules from the data itself, we represent them as a structured rule set rather than as hand-written queries. Each rule states its class, the property it checks, its kind and its parameters (e.g.\ the allowed value classes), together with its origin (initial, mined or manual) and the history of decisions applied to it. The SPARQL queries are generated from this rule set. Besides the five kinds of the initial rules, the rule set supports three further kinds. Two of them concern cardinality: a property is required for every item of a class (e.g.\ every model must have a \textit{MaRDI profile type}, and its value must be \textit{MaRDI model profile}), and a property occurs at most $N$ times per item (e.g.\ a formula has at most one \textit{defining formula}). The third is a one-directional variant of the co-occurrence rule: the presence of one property requires another, but not vice versa. Mining measures such dependencies separately for each direction, so each direction is proposed as a rule of its own; approving both directions is equivalent to a co-occurrence rule such as the initial one for \textit{defining formula} and \textit{in defining formula}. 

New rules are mined from the live MathModDB subgraph, i.e.\ all items of a class with \textit{community: MathModDB}. For each class, the miner collects the value classes of all item-valued statements, all qualifier values, and the number of statements per property and item, and compares them with the existing rules. It proposes (i) a new rule for a property or qualifier that no rule covers yet, (ii) an extension of an existing rule for a value class or qualifier value it currently rejects, (iii) a required property if at least 50\,\% of the items have it, with a fixed value if at least 90\,\% of them share one, (iv) an upper bound of one if at least 90\,\% of the items with the property have exactly one statement, and (v) a dependency between two properties if at least 90\,\% of the items with the first also have the second, unless one of them occurs on at least 90\,\% of the items anyway, in which case a required property fits better. Value and qualifier patterns are proposed regardless of frequency, so that every pattern is reviewed; only qualifiers with free-text values, such as names, are proposed solely when they take at most 20 distinct, repeating values. A new rule starts with the values observed at least three times, and rarer values are proposed one by one as extensions. Structural proposals (iii)--(v) are restricted to properties used by at least 10 items and 10\,\% of the class, since identifiers imported from Wikidata occur on only a few items and would otherwise produce thousands of spurious proposals. All thresholds are configurable parameters of the miner. The properties \textit{instance of} and \textit{community}, which define the items under validation, are never mined.

Each proposal becomes a rule only after an expert approves it. The reviewer approves, rejects or defers each proposal. Approving creates or extends a rule, rejecting keeps the proposal from being suggested again, and deferring leaves it open for a later round; every decision can be revised later, which disables the rule or removes the added values. Rejecting does not hide errors in the data: if a rejected pattern stems from wrong statements, these remain violations of the existing rules and are reported by validation. Mining thus never turns the data into rules on its own: the data only suggests what to check, and the expert decides what is correct.
 
\section{Evaluation on the live MaRDI portal}
\label{sec:Evaluation}

\subsection{Setup}
We applied the approach to the MathModDB subgraph of the live MaRDI portal in two rounds, following a fixed protocol. One author decided on all proposals; part of these decisions were later revised together with a second author. In round~1, we mined all seven classes, decided on every proposal and validated the data with the resulting rules. The violations were then corrected on the portal, without changing any rule. 
In round~2, we validated the corrected data with the unchanged rules, mined again and decided on the remaining proposals. Every step was archived together with the rule set, all decisions and the validation results; the final archive is available as supplementary material~\cite{mmdb_supplement_v2}. Tab.~\ref{tab:data} gives the size of MathModDB at the time of the final run (November 2026). The high number of properties for academic disciplines and quantity kinds stems from external identifiers imported from Wikidata, each a property of its own and many occurring on only a few items: 160 of the 201 properties used by academic disciplines are external identifiers, and about two thirds of those used by quantity kinds.

\begin{table*}[h]
  \caption{MathModDB at the time of the final run (November 2026).}
  \label{tab:data}
  \begin{tabular}{cccc}
    \toprule
    Class & Items & Statements & Properties used\\
    \midrule
    Academic Discipline & 51 & 966 & 201 \\
    Research Problem & 107 & 722 & 16 \\
    Mathematical Model & 235 & 3,323 & 27 \\
    Formula & 735 & 8,722 & 41 \\
    Computational Task & 177 & 2,129 & 17 \\
    Quantity & 833 & 4,910 & 97 \\
    Quantity Kind & 63 & 1,088 & 138 \\  
    \midrule
    Total & 2,201 & 21,860 & \\
    \bottomrule
    \end{tabular}
\end{table*}

\subsection{Mining and review}
Mining produced 184 proposals, of which the reviewer approved 51 (28\,\%): 48 new rules and three extensions of initial rules; 133 were rejected (Tab.~\ref{tab:proposals}). Acceptance differed strongly by kind. Proposals restricting the class of a value and upper bounds on the number of statements were accepted in more than half of the cases, while none of the 79 proposals for qualifier values was. No proposal was deferred; every proposal was decided in the round in which it appeared. The errors in the data were found by validating against the approved rules (Sec.~\ref{sec:Violations}), not while reviewing the proposals. The three accepted extensions added roles of computational tasks that the initial rules had wrongly rejected, which removed all nine violations the initial rules reported for that class. A first run without the minimum of 10 items and 10\,\% of a class for structural proposals produced about 6,100 proposals, almost all caused by identifiers imported from Wikidata that occur on only two or three items.

\begin{table*}[h]
  \caption{Proposals and decisions by kind, over all classes.}
  \label{tab:proposals}
  \begin{tabular}{cccc}
    \toprule
     Kind of proposal & Proposed & Approved & Rate \\
     \midrule
     Value class (new rule) & 43 & 24 & 56\,\% \\
     At most $N$ statements & 27 & 15 & 56\,\% \\
     Required property & 24 & 7 & 29\,\% \\
     Property requires another & 8 & 2 & 25\,\% \\
     Qualifier values (new rule) & 79 & 0 & 0\,\% \\
     Extension of an initial rule & 3 & 3 & 100\,\% \\
     \midrule
     Total & 184 & 51 & 28\,\% \\
     \bottomrule
     \end{tabular}
\end{table*}

After inspecting the resulting violations, the reviewer revisited the round-1 decisions together with a second author, a domain expert. Sixteen decisions changed. Eight approved value-class rules on general relations were withdrawn: \textit{has part(s)}, \textit{part of}, \textit{subclass of}, \textit{opposite of} and \textit{has part(s) of the class} for academic disciplines, quantities and quantity kinds, and \textit{assumes} for research problems. On the other hand, eight rejected proposals were approved, mostly upper bounds of one statement (for the Wikidata QID, the defining formula and the MaRDI profile type) and a value class for \textit{describes a project that uses}. The number of approved proposals was unchanged, while the violations reported on the original data fell from 68 to 33; all numbers below refer to the revised decisions. This revision shows the intended use of the approach: violations make the consequences of a rule visible, and decisions can be revised in the light of them. In the terminology of Ferranti et al.~\cite{Ferranti2025repairs}, these revisions are repairs of the constraint definitions, whereas the corrections on the portal reported below are instance-level repairs.

\subsection{Rules and coverage}
\label{sec:Coverage}

The rule set grew from initially 57 rules to 105: 24 mined rules restrict the class of a value, 15 limit the number of statements, 7 require a property (for each class, the MaRDI profile type with its class-specific value) and 2 require one property given another. We measure coverage as the share of a class's statements whose property is checked by at least one rule, not counting \textit{instance of} and \textit{community}. This measure differs from the property coverage reported by tools such as InteGraality\footnote{\url{https://www.wikidata.org/wiki/Wikidata:InteGraality}} on Wikidata, which shows the share of items in a set that carry a given property and thus measures the completeness of the data; our measure instead quantifies how much of the existing data is checked by validation rules, and the two are complementary. Over all classes, coverage rose from 53.5\,\% to 84.0\,\% of the statements (Tab.~\ref{tab:coverage}). The largest gain is for quantities (8.6\,\% to 76.5\,\%); academic disciplines and quantity kinds remain lower because most of their properties are identifiers imported from Wikidata, which we deliberately do not check.

\begin{table*}[h]
  \caption{Rules and coverage of statements per class, initial and final rule set.}
  \label{tab:coverage}
  \begin{tabular}{ccccc}
    \toprule
    Class & Initial rules & Mined rules & Coverage initial & Coverage final \\
    \midrule
    Academic Discipline & 4 & 6 & 21.7\,\% & 34.2\,\% \\
    Research Problem & 4 & 5 & 55.7\,\% & 82.9\,\% \\
    Mathematical Model & 10 & 7 & 72.4\,\% & 90.5\,\% \\
    Formula & 13 & 9 & 72.6\,\% & 93.2\,\% \\
    Computational Task & 12 & 4 & 74.7\,\% & 92.4\,\% \\
    Quantity & 8 & 9 & 8.6\,\% & 76.5\,\% \\
    Quantity Kind & 6 & 8 & 31.1\,\% & 53.3\,\% \\
    \midrule
    Total & 57 & 48 & 53.5\,\% & 84.0\,\% \\
    \bottomrule
    \end{tabular}
\end{table*}

\subsection{Violations and data quality}
\label{sec:Violations}

Tab.~\ref{tab:violations} separates the effect of the rules from the effect of data fixes. On the original data, the initial rules reported 11 violations, nine of which were caused by the incomplete role list removed through the extensions above. The rule set after round~1 reported 33 violations on the same data. These included links to merged and deleted items, values of the wrong class (e.g.\ \textit{named after} not pointing to a human), formulas and quantities with more than one \textit{defining formula}, and quantities with a \textit{defining formula} but no \textit{in defining formula} statements (11 cases). After the data had been corrected, the same rules reported no violations. The final rule set reported three errors coming from research problems whose \textit{describes a project that uses} statement does not point to software, found by a rule approved in round~2. All three errors were corrected afterwards on the portal.

\begin{table*}[h]
  \caption{Violations per class for each combination of rules and data.}
  \label{tab:violations}
  \begin{tabular}{ccccc}
     \toprule
 & \multicolumn{2}{c}{Original data} & \multicolumn{2}{c}{Corrected data} \\
     Class & Initial rules & Round-1 rules & Round-1 rules & Final rules \\
     \midrule
     Academic Discipline & 0 & 3 & 0 & 0 \\
     Research Problem & 0 & 0 & 0 & 3 \\
     Mathematical Model & 1 & 4 & 0 & 0 \\
     Formula & 1 & 10 & 0 & 0 \\
     Computational Task & 9 & 0 & 0 & 0 \\
     Quantity & 0 & 16 & 0 & 0 \\
     Quantity Kind & 0 & 0 & 0 & 0 \\
     \midrule
     Total & 11 & 33 & 0 & 3 \\
     \bottomrule
  \end{tabular}
\end{table*}

To assess precision, we inspected every violation reported by the round-1 rules on the original data rather than a sample. All 33 were confirmed as errors in the data, a precision of 100\,\%, and all 33 of them were corrected on the portal. The three violations found by the rule approved in round~2 were likewise confirmed as errors, so none of the violations reported by the approved rules was a false alarm.  

\subsection{Limitations}

The evaluation has several limitations. All decisions were taken by one author and partly revised jointly with a second; since no decision was made independently by two people, we cannot report agreement between reviewers. The mining thresholds are plausible defaults, not tuned values. Validation selects items by their best-ranked \textit{instance of} statement and their \textit{community} statement, so MathModDB items missing either are not checked at all. Finally, the portal is live: the numbers refer to the state of November 2026 and are reproducible from the archived results, not necessarily from the portal itself.

\section{Discussion}
\label{sec:Discussion}

In this paper, we have presented a methodology for migrating a formally modelled OWL ontology into a Wikibase instance, demonstrated for the example of MathModDB, including remodelling strategies for OWL constructs. To this end, we have developed a three-pass workflow for the automatic migration from OWL to Wikibase. Finally, we have developed a validation approach to preserve ontological integrity after the migration: the constraints of the original ontology, first expressed as EntitySchemas, were translated into SPARQL-based rules, which are extended by rules mined from the knowledge graph and approved by a domain expert.

We documented the remodelling decisions required to map the OWL data model onto Wikibase (and eventually Wikidata). In doing so, not all OWL object properties transferred in a one-to-one fashion. Instead, properties referring to the role of objects were modelled with the help of qualifiers. Following general Wikibase conventions, we did not store the inverse or symmetric direction of an object property as a separate statement, since doing so would introduce redundancy that could drift out of sync as items are edited, merged, or deleted by the community. In addition, boolean OWL data properties were modelled as multiple items per entity type (e.g. an \textit{is linear} flag became separate \textit{linear formula}, \textit{linear model} and \textit{linear task} items).  

Note that the challenges we addressed here are not unique to MathModDB: they arise whenever a formally modelled dataset is brought into Wikidata or a Wikibase instance. With the aim of enabling continuous, community-driven curation, validation is required to sustain data quality. Moreover, these challenges are not limited to migration scenarios: the same question of maintaining structured, quality-controlled data in an open environment arises equally in projects designed for Wikidata from the outset, as illustrated by the community-curated tool registry for digital humanities built on Wikidata~\cite{grallert2026open}. 

Restricting validation to items with \textit{community: MathModDB} raises the question of items that belong to more than one community, a situation that is common on Wikidata and may arise in the MaRDI knowledge graph as further communities create overlapping items. Such an item is checked by the rules of each community it belongs to. Since our rules mostly require statements or restrict the values of properties used by MathModDB, without forbidding additional statements, an item can usually satisfy several rules at once. Conflicts arise where two communities restrict the same property differently, e.g.\ when a value-class rule of one community flags a value that another community considers valid. Validation then makes the conflict visible, but resolving it requires coordination between the communities, for instance by agreeing on shared rules for the overlapping classes.

So far we have manually populated the MathModDB knowledge graph. As an alternative, MaRDMO~\cite{reidelbach2025mardmofuturegatewayfair}, a plugin for the Research Data Management Organiser (RDMO) tailored to mathematics, was developed. Based on user dialogues, this tool substantially simplifies the process of entering new items. Since the data model of MathModDB is built into these dialogues, MaRDMO guides contributors to enter items and relations that conform to it. In combination with the rule-based validation, MaRDMO maintains the high quality of the MathModDB knowledge graph and reduces potential sources of errors introduced by non-curated community editing.

\section{Outlook}
\label{sec:Outlook}

Building on the work presented here, several directions remain to be explored. During remodelling, items and properties from Wikidata were reused wherever possible, thus eventually opening a pathway to data donation from MathModDB to Wikidata. However, eight object properties specific to applied mathematics still lack a Wikidata counterpart (Tab.~\ref{tab:ObjectPropMappingTable}): \textit{specialized by}, \textit{assumes}, \textit{approximated by}, \textit{discretized by}, \textit{linearized by}, \textit{modelled by}, \textit{nondimensionalized by} and \textit{has weak formulation}. This gap reflects a broader under-representation of applied mathematics semantics within Wikidata~\cite{schubotz2023bravo}, an issue also present within the WikiProject Mathematics\footnote{\url{https://www.wikidata.org/wiki/Wikidata:WikiProject_Mathematics}}, a community effort coordinating mathematical content and modelling conventions on Wikidata. We plan to propose these properties to Wikidata through its property proposal process\footnote{\url{https://www.wikidata.org/wiki/Wikidata:Property_proposal}}, in coordination with the WikiProject Mathematics. Beyond describing models, MathModDB could also link to executable implementations of their formulas: analytical solutions such as the Kirsch solution for the running example could be implemented in Wikifunctions\footnote{\url{https://www.wikifunctions.org}}, the Wikimedia library of functions, and connected to the corresponding formula items, so that they can be evaluated directly from the knowledge graph.

In addition, validation is currently triggered manually. Since the validation queries are generated from the rule set, they could be published as complex constraints on the talk pages of the checked properties, so that violations are reported daily on the portal where editors work, while the rule set remains the single source of truth for decisions and mining. This requires setting up the complex constraint template and a reporting bot on the portal. Future work will also repeat the mining at regular intervals so that the rules evolve together with the data model rather than being revised only occasionally. Since the qualifier proposals were all rejected in our evaluation, we also plan to refine how qualifier patterns are mined, and to involve further domain experts in the review to obtain independent decisions and measure agreement between reviewers.




\bibliography{references}

\appendix


\end{document}